\documentclass[aps,prl,reprint,superscriptaddress,showpacs,showkeys,groupedaddress]{revtex4-2}
\usepackage{latexsym,amssymb,amsfonts,mathrsfs,graphicx,color,amsmath}
\usepackage[dvipsnames]{xcolor}
\usepackage{gensymb}
\usepackage{siunitx}
\usepackage{soul}

\begin{document}

\title{Shear and confinement control bacterial accumulation in narrow ducts}

% Authors
\author{Andy S. Garc{\'i}a-Gordillo}
%\affiliation{Department of Physics, University of Colorado, Boulder, CO 80309, USA}

\author{Ameya G. Prabhune}
%\affiliation{Department of Physics, University of Colorado, Boulder, CO 80309, USA}

\author{Nuris Figueroa-Morales}
\email[Corresponding author: ]{nuris.figueroa@colorado.edu}
\affiliation{Department of Physics, University of Colorado, Boulder, CO 80309, USA}

% \date{\today}
% \vspace{3cm}

% Comment functions
%\newcommand{\fix}[1]{\textcolor{red}{#1}}
\newcommand{\nf}[1]{\textcolor{blue}{#1}}
\newcommand{\agp}[1]{\textcolor{red}{#1}}
\newcommand{\ag}[1]{\textcolor{orange}{#1}}

\begin{abstract}
\vspace{0.2cm}
Bacterial transport through confined environments influences microbial dispersal, surface colonization, and biofilm formation, yet how confinement and flow determine bacterial accumulation remains unclear. Here, we show that motile \textit{Escherichia coli} accumulate to concentrations up to fourteen times that of the supplying reservoir in straight microfluidic channels, without bacterial growth or imposed chemical gradients. Accumulation increases with confinement and decreasing flow velocity. Long-duration measurements at multiple positions along the channels reveal a downstream-propagating concentration front that advances substantially more slowly than the carrier fluid, with local concentrations taking several minutes to tens of minutes to reach steady state. We find that the concentration enhancement arises from two contributions: activity-induced differences in bacterial fluxes entering the channels and retention through competing downstream and upstream transport. A two-population model captures the internal transport dynamics across 24 combinations of confinement and flow, with proposed functional forms for the times spent in each state. This allows us to infer exchange rates inaccessible to conventional short-trajectory measurements. These rates also determine the longitudinal dispersion of the advancing front. Our results provide a quantitative framework for understanding microbial transport and retention in natural and engineered confined environments.

\end{abstract}

\maketitle

% \section{Introduction}

The concentration of swimming bacteria in confined flows can greatly exceed that of the suspension entering them \cite{Altshuler2013, brown2025boundary, palos2026contamination}. Unlike passive particles, like polystyrene beads, bacteria can swim across streamlines and against the flow \cite{Hill2007, Kaya2012, Marcos2012, Figueroa2015, figueroa2020contamination}, producing substantial enrichment \cite{Altshuler2013, figueroa2020contamination} even in the absence of growth or chemical gradients.  What determines the bacterial concentration established within a confined flow, and how does this concentration develop over time? This question has implications for microbial transport and retention in environments ranging from soil pores and filtration membranes to medical conduits, where local concentration increases may promote biofilm formation, genetic exchange, and other collective behaviors \cite{mukherjee2019bacterial, mitra2024combatting, michaelis2023horizontal, madsen2012interconnection}. 

Several physical mechanisms govern bacterial redistribution in confined flows.  Hydrodynamic interactions and steric constraints promote accumulation of swimming bacteria near solid surfaces \cite{Lauga2006, Berke2008, perez2024accumulation}. 
Bacteria accumulate in high shear regions \cite{Rusconi2014} near the surfaces of conduits, a phenomenon that can be explained with bacterial activity alone \cite{Ezhilan2015, peng2020upstream, brown2025boundary, palos2026contamination}, without invoking hydrodynamic attraction to the surfaces. 
Elongated swimmers also perform modified Jeffery orbits that lead to migration and trapping in quasi-periodic orbits \cite{ZottlStark2012, zottl2013periodic,  junot2019swimming}, while bacterial fore-aft asymmetry and flagellar chirality lead to shear-oriented swimming known as bacterial rheotaxis \cite{Marcos2012, Kaya2012, Figueroa2015, mathijssen2019oscillatory}. Near the channel corners, bacteria swim upstream \cite{Hill2007, Figueroa2015, figueroa2020contamination, tao2026invasion} using a boundary layer with a reduced fluid velocity of thickness that depends on the shear rate of the imposed flow \cite{Figueroa2015}. Together, these mechanisms generate distinct transport pathways in the bulk and near the boundaries, whose relative contributions depend on confinement and flow. 

% FIG 1 in 1 and 1/2 columns
	\begin{figure*}[!t]
		\centering
		\begin{minipage}[c]{12.7cm}
			\includegraphics[width=\textwidth]{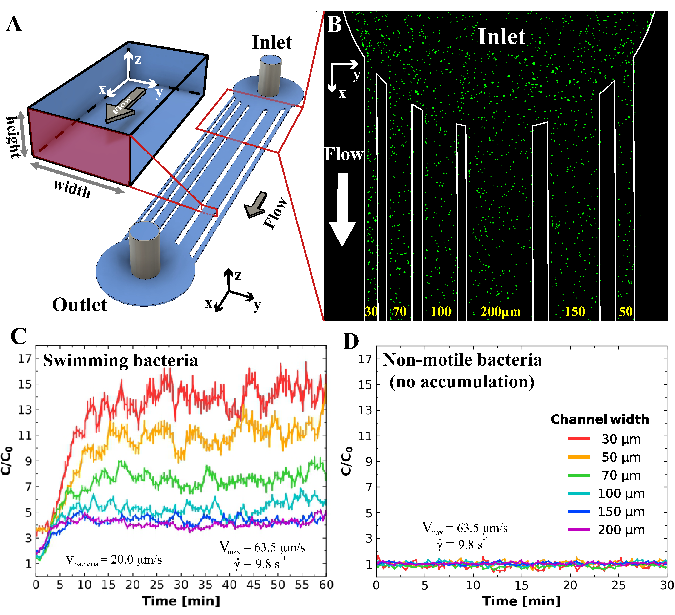}
		\end{minipage}
		\hspace{0.4cm}
		\begin{minipage}[c]{4.3cm}
			\raggedright
			\caption{(A) Schematic of the multichannel microfluidic device, showing six parallel channels (30–200~$\mu$m wide, 12.4~$\mu$m high) connected to common inlet and outlet reservoirs 14~mm apart. Channel widths and reservoir diameter (1 mm) are drawn to scale; channel lengths are shortened for clarity. (B) Representative image of fluorescent \textit{E. coli} entering the channels before flow-dependent accumulation. (C) Normalized bacterial concentration for motile bacteria, $C/C_0$, shows accumulation across channels of different widths. (D) Non-motile bacteria show no accumulation under the same flow conditions. Panels C and D show concentrations measured 3.58~mm from the inlet. Channel-width legend applies throughout the paper.}
			\label{fig:Setup}
		\end{minipage}
	\end{figure*}

At the population scale, continuum models have described bacterial transport by coupling advection and diffusion in the channel interior with migration along its boundaries \cite{Figueroa2013, palos2026contamination, maretvadakethope2023interplay}. Such approaches reproduce the concentration enhancement observed downstream of a microfluidic constriction \cite{Altshuler2013, Figueroa2013, maleki2024activity}, and particle-based simulations capture wall accumulation and upstream swimming in straight channels and nozzles \cite{costanzo2012transport, potomkin2017focusing}. Other theoretical frameworks, including extensions of Taylor--Aris dispersion, account for bacterial self-propulsion and shear-induced reorientation to predict effective drift velocities and dispersion coefficients \cite{peng2020upstream, ganesh2023numerical}, while kinetic models predict the spatial redistribution of swimmers across confined channels \cite{Ezhilan2015}. Strongly enhanced bacterial dispersion has been observed in structured flows \cite{dehkharghani2019bacterial, Dentz_Creppy_Douarche_Clement_Auradou_2022}. However, experiments that follow the development of bacterial accumulation along channels fed continuously by a reservoir, and relate it to transport in the bulk and near the edges, are still lacking. In particular, the transient development of bacterial accumulation has been overlooked.

Here, we show that swimming bacteria can accumulate to nearly fourteen times their inlet concentration in straight microfluidic channels, without bacterial growth or chemical gradients. The concentration enhancement results from both unequal bacterial influx into the channels and confinement-dependent retention within them. Accumulation develops through a downstream-propagating front that advances slower than the injected fluid.  The accumulated state takes several minutes to tens of minutes to develop depending on confinement, flow, and position. Combining these measurements with a minimal two-population model, we connect concentration enhancement and front propagation to the exchange between downstream and upstream swimming bacteria. The concentration transients allow us to infer exchange rates between the upstream and downstream swimmers that cannot be resolved from the short trajectories obtained by conventional Eulerian imaging. These rates determine the effective longitudinal dispersion, linking bacterial accumulation and front spreading to a common microscopic transport mechanism.

\section{Results and Discussion}

	\subsection{A. Bacterial accumulation is enhanced by confinement and reduced flow.}

To investigate how confinement and flow regulate bacterial accumulation, we designed a microfluidic device where six parallel channels share common inlet and outlet (Fig. \ref{fig:Setup}A). The channels have identical heights (12.4~$\mu$m) but different widths (30~$\mu$m, 50~$\mu$m, 70~$\mu$m, 100~$\mu$m, 150~$\mu$m, and 200~$\mu$m), allowing us to explore lateral confinement while supplying all channels with bacteria of the same metabolic activity. We injected a dilute suspension of motile \textit{Escherichia coli} (strain AB1157) of average speed $20.0~\mu$m/s (with standard deviation $9.7~\mu$m/s) that express green fluorescent protein (GFP), mixed with polystyrene tracer particles, and quantified bacterial concentrations and fluid velocities using fluorescence microscopy and particle tracking (Fig. \ref{fig:Setup}B).

		\begin{figure*}[!t]
			\includegraphics[width=\textwidth]{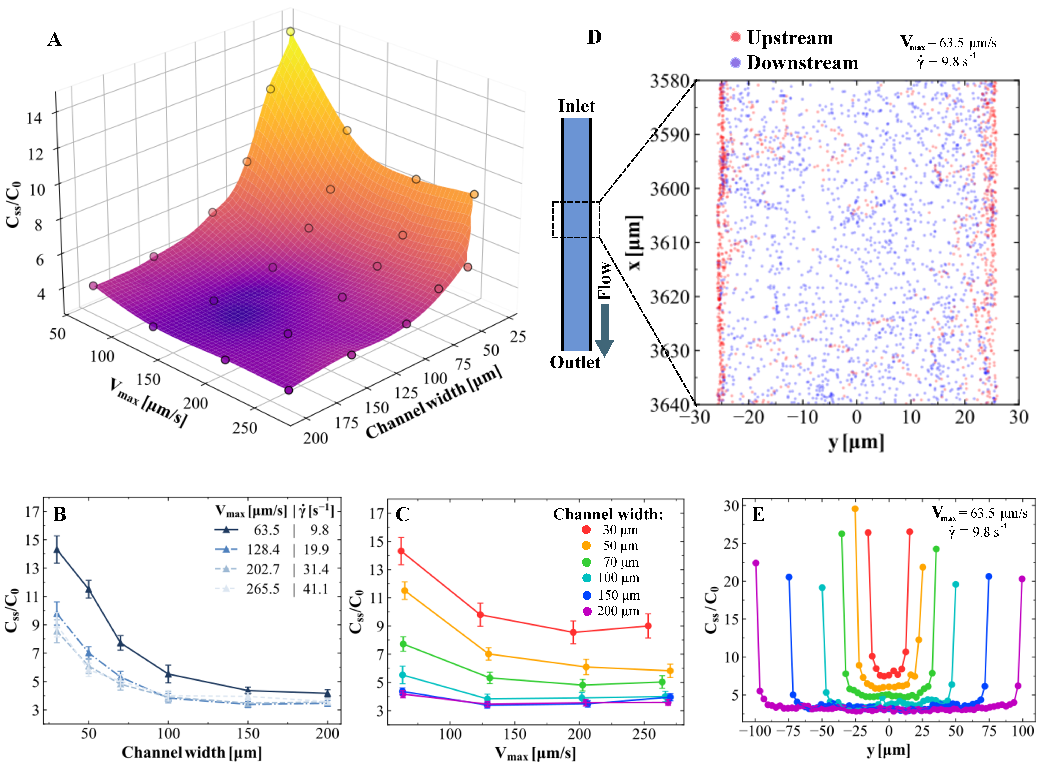}
			\caption{(A) Steady-state bacterial concentration, $C_{ss}/C_0$, as a function of channel width and maximum flow velocity, $V_{max}$. Points represent measurements; the surface shows smooth interpolation. (B, C) Projections onto the concentration-confinement and concentration-velocity planes. Error bars indicate standard deviations (standard errors of the mean are below 1\%). 
            (D) Representative spatial distribution of swimming bacteria in a 50 $\mu$m-wide channel at $V_{max}=63.5~\mu$m/s and $\dot{\gamma}=9.8~\mathrm{s}^{-1}$. Upstream- and downstream-swimming bacteria are shown in red and purple, respectively. (E) Transverse local bacterial concentration profiles, independent of swimming direction, averaged over 5 min under steady-state conditions at the same flow conditions. Bacteria accumulate more near the channel sides, and the concentration at the channel center increases with confinement.}
			\label{fig:3D_plot}
		\end{figure*}

		% One column and a half
		\begin{figure*}[!t]
			\centering
			\begin{minipage}[c]{12.7cm}
				\includegraphics[width=\textwidth]{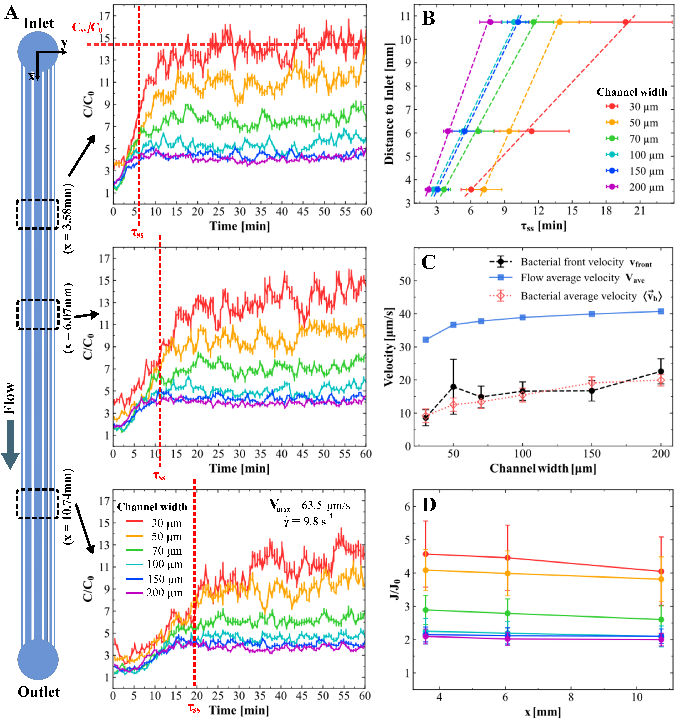}
			\end{minipage}
			\hspace{0.4cm}
			\begin{minipage}[c]{4.3cm}
	\caption{(A) Device schematic at scale (left) showing the three measurement positions along the 14~mm channels. For each region, we show the evolution of the normalized concentration $C/C_0$ in time.  Horizontal and vertical red dashed lines mark the steady-state concentration $C_{ss}$ and the characteristic accumulation time $\tau_{ss}$, respectively, for the 30 $\mu$m channel. (B) Axial position versus $\tau_{ss}$ for all channel widths, showing constant-velocity front propagation that slows with increasing confinement. Error bars in (B) represent measurement uncertainties. (C)~Concentration front velocity (from panel B), bacterial average velocity, and channel-averaged flow velocity versus channel width. The front velocity matches the bacterial average velocity, indicating that the front travels with the bacteria rather than with the bulk flow. (D)~Normalized bacterial flux density $J/J_0$ with respect to passive transport ($J_0=V_{\mathrm{ave}}C_0$), versus axial position for each channel width . Error bars in B--D are standard deviations; the corresponding standard errors of the mean are below $1\%$ and not visible in the plot.}
				\label{fig:three_regions}
			\end{minipage}
		\end{figure*}

Because all channels have the same height, which is smaller than all widths, their maximum flow velocities and average shear rates differ by less than 5\% under the same imposed pressure drop. We therefore characterize each experiment by the average maximum flow velocity and average shear rate, $V_{max}$ and $\dot{\gamma}$, across the six channels. Throughout, we use capital $V$ for fluid velocities and lowercase $v$ for bacterial velocities. To ensure consistency in the initial conditions between different fluxes, before each measurement, we applied a strong flow ($V_{max}\approx2300$~$\mu$m/s) for 5~min to remove previously accumulated bacteria and establish a reproducible initial state.
We then rapidly reduce the flow to the target velocity ($V_{max}<200$~$\mu$m/s) in one second and monitor bacterial transport at three axial positions along the channels (3.58~mm, 6.07~mm, and 10.74~mm from the inlet) by automatically cycling through them.

Upon reducing the flow, motile bacteria progressively accumulate within the channels, reaching concentrations up to fourteen times higher than the inlet concentration (Fig.~\ref{fig:Setup}C). Nonmotile bacteria do not show measurable accumulation under comparable conditions (Fig.~\ref{fig:Setup}D), establishing that motility is essential for the observed concentration enhancement. 

The steady-state concentration landscape (Fig.~\ref{fig:3D_plot}A--C) reveals that bacterial accumulation increases systematically with decreasing channel width and flow velocity.
Upstream-swimming bacteria preferentially accumulate near the channel edges (Fig. \ref{fig:3D_plot}D and Supporting video 1). Transverse concentration profiles reveal pronounced near-wall enrichment across all channel widths, while the bulk concentration also increases under stronger confinement (Fig. \ref{fig:3D_plot}E).

\subsection{B. Bacterial accumulation propagates downstream as a constant-velocity concentration front.}

To understand the accumulation dynamics, we measure the bacterial concentration at three downstream positions for all channel widths at the lowest flow velocity, $V_{max}=(63.5\pm0.8)~\mu$m/s (Fig.~\ref{fig:three_regions}A). We define the characteristic accumulation time $\tau_{ss}$ as the time at which the concentration reaches the midpoint between its initial value $C_i$ and steady-state value $C_{ss}$. For the 30~$\mu$m-wide channel, horizontal and vertical red dashed lines indicate $C_{ss}$ and $\tau_{ss}$, respectively. Depending on channel width and axial position, $\tau_{ss}$ ranges from a few minutes to approximately 20~min. Its linear increase with distance from the inlet (Fig.~\ref{fig:three_regions}B) shows that accumulation develops through a concentration front that propagates downstream at constant speed rather than simultaneously throughout the channel.

The front velocity $v_{front}$ ranges from approximately 9~$\mu$m/s in the 30~$\mu$m-wide channel to 23~$\mu$m/s in the 200~$\mu$m-wide channel. The $\tau_{ss}$ landscape for all measured flows and confinements at $x=3.58$~mm is shown in Fig.~\ref{fig:tau_ss_3D_plot}.

The concentration front propagates more slowly than the channel-averaged fluid velocity $V_{ave}$. The front speed $v_{front}$ matches the average bacterial velocity $\langle \vec{v}_b \rangle$ (Fig.~\ref{fig:three_regions}C). 
We calculate $\langle \vec{v}_b \rangle = \left< \frac{1}{N}\sum_{i=1}^{N}\vec{v}_i \right >_t$, where $\vec{v}_i$ is the instantaneous velocity of bacterium $i$ and $\langle\cdot\rangle_t$ denotes temporal averaging. This average includes both upstream- and downstream-moving bacteria, contributing with opposite signs along the flow direction, which explains why the net bacterial transport is several times slower than that of the fluid.

The bacterial flux density $J$, normalized by the passive-tracer reference $J_0=V_{ave}C_0$, remains approximately constant along each channel (Fig.~\ref{fig:three_regions}D). The largest decrease between the first and last measurement positions is only 11\%, occurring in the narrowest channel, indicating that the system is close to steady state and supporting a stationary treatment of bacterial transport within the channels. 

Remarkably, $J/J_0$ differs substantially between channels, reaching approximately 4.5 in the narrowest one, despite their common reservoir and nearly identical mean fluid velocities (Fig.~\ref{fig:three_regions}D). This excess over the passive-advection reference originates in the bacterial activity. However, the enhanced influx alone cannot explain the observed fourteenfold concentration increase, indicating an additional contribution from bacterial retention within the channels.

\subsection{C. Bacterial accumulation results from differential influx and retention.}

To explain bacterial retention within the channels, we examine the exchange between upstream- and downstream-moving populations. As shown in Fig.~\ref{fig:3D_plot}D, downstream-moving bacteria occupy predominantly the channel bulk and the top and bottom surfaces, while upstream swimmers concentrate along the edges.
Building on earlier continuum descriptions of bulk and boundary transport \cite{Figueroa2013, palos2026contamination, tailleur2008statistical, ahmed2008experimental}, we introduce a minimal one-dimensional model with two exchanging populations: downstream-moving bacteria of concentration $C_D(x,t)$ and upstream-moving bacteria of concentration $C_U(x,t)$, where $x$ is the axial coordinate along the flow. Their dynamics follow coupled advection--diffusion equations:
		\begin{align}
			\frac{\partial C_D}{\partial t} & =
				-v_D \frac{\partial C_D}{\partial x} + D_D \frac{\partial^2 C_D}{\partial x^2} - k_{DU}\, C_D + k_{UD}\, C_U,
			\label{eq:Cd}                       \\[5pt]
			\frac{\partial C_U}{\partial t} & =
				\phantom{-}v_U \frac{\partial C_U}{\partial x} + D_U \frac{\partial^2 C_U}{\partial x^2} + k_{DU}\, C_D - k_{UD}\, C_U.
				\label{eq:Cu}
		\end{align}
Here $v_D$ and $v_U$ are the positive downstream and upstream bacterial speeds, $D_D$ and $D_U$ are effective diffusion coefficients, and $k_{DU}$ and $k_{UD}$ are the transition rates between the two populations.

At the inlet ($x=0$), the downstream-moving population receives bacteria from the reservoir at a flux density $J = V_{ave}C_{in}$, where $C_{in}$ is the effective inlet concentration supplying each channel and may differ from the reservoir concentration $C_0$ due to heterogeneities in the inlet concentration. Additionally, upstream swimmers that reach the inlet  re-enter the downstream population (flux density equal to $v_U C_U(0)$), as observed from videos of the inlet (Supporting video 2). At the outlet ($x=L$), we impose zero axial concentration gradients for both populations, approximating the connection to the outlet reservoir as an open boundary with negligible diffusive flux. 
        \begin{align}
            \left. \left( v_D C_D - D_D \frac{\partial C_D}{\partial x} \right) \right|_{x=0}
            & = V_{ave}\, C_{in} + v_U\, C_U(0), \label{eq:inlet_flux}       \\[10pt]
            \left. \frac{\partial C_U}{\partial x} \right|_{x=0} = \left. \frac{\partial C_D}{\partial x} \right|_{x=L}
            & = \left. \frac{\partial C_U}{\partial x} \right|_{x=L} = 0.
            \label{eq:outlet_flux}
        \end{align}

For a spatially uniform steady state, exchange balance fixes the population ratio,
\begin{equation}
\frac{C_U}{C_D}=\frac{k_{DU}}{k_{UD}}\equiv r, \label{eq:concentration_rate_ratio}
\end{equation}
where $C_U$ and $C_D$ can be measured experimentally.
Because upstream swimmers reaching the inlet are recycled, the net channel flux equals the imposed reservoir flux:
\begin{equation}
v_DC_D-v_UC_U=V_{ave}C_{in}. \label{eq:net_flux}
\end{equation}
Defining the dimensionless velocities $\beta_D=v_D/V_{ave}$ and $\beta_U=v_U/V_{ave}$, the steady-state total concentration $C_{ss}=C_D+C_U$ becomes
\begin{equation}
\frac{C_{ss}}{C_{in}}=\frac{1+r}{\beta_D-r\beta_U}=\frac{V_{ave}}{v_{eff}}, \label{eq:concentration_ss_model}
\end{equation}
where $v_{eff}=(v_D-rv_U)/(1+r)$ is the net bacterial drift velocity. This result explains the accumulation: upstream swimming reduces the net downstream transport velocity, building up the bacterial concentration in a way that satisfies the continuity equation $C_{ss} v_{eff} = C_{in} V_{ave}$. A spatially uniform steady state with positive concentration requires $\beta_D>r\beta_U$, i.e., a positive net drift $v_{\mathrm{eff}} > 0$, so that bacteria effectively enter the channel. If this condition fails, bacteria accumulate at the inlet. In the long-time dispersive regime, the concentration front advances at $v_{front}=v_{eff}$.

		\begin{figure*}[!t]
			\includegraphics[width=\textwidth]{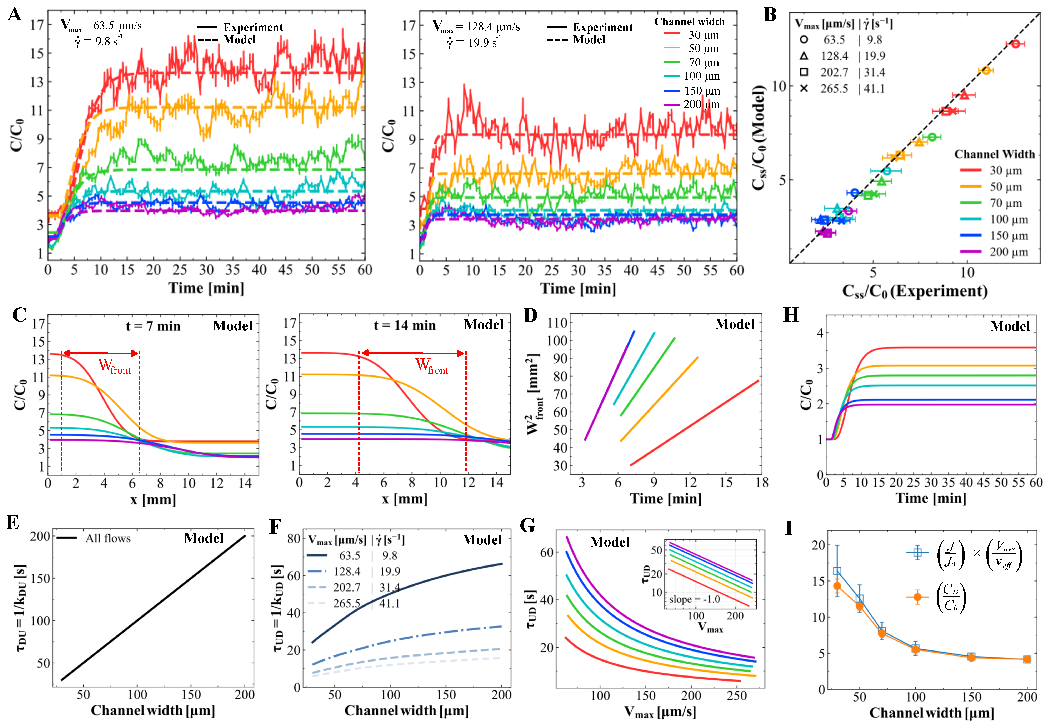}
			\caption{ Agreement between experiments and the two-population model. (A)
            Measured (noisy) and simulated (dashed) $C/C_0$ versus time in channels of
            30--200~$\mu$m width at $V_{max}=(63.5\pm0.8)~\mu$m/s (left) and
            $(128.4\pm0.8)~\mu$m/s (right). The same parameters $a$, $b$ and $\ell_c$ fit all
            four flows without refitting; the other two flows are shown in Fig.~\ref{fig:last_flows_sim_and_exp}. (B) Measured vs. modeled $C_{ss}/C_0$ at x = 3.58 mm for the four flows (marker shape) and six channel widths (color) (dashed line: perfect agreement). (C)
            Simulated $C/C_0$ versus $x$ at $t=7$ and 14~min for $V_{max}=63.5~\mu$m/s,
            showing the advancing front and its width $W_{front}$. (D) Squared front width
            $W_{front}^2$ versus time, with $W_{front}$ defined as four standard deviations
            of $\partial_x C$ (see Supporting Information). (E) Bulk-to-edge time
            $\tau_{DU}=1/k_{DU}=w/a$ versus channel width, independent of flow. (F)
            Edge-to-bulk time $\tau_{UD}=1/k_{UD}$ versus channel width for four flows. (G)
            $\tau_{UD}$ versus $V_{max}$ for each width; the inset shows the same data on
            log--log axes with slope $-1.0$. (H) Simulated $C/C_0$ versus time for each channel width, assuming the same inlet concentration $C_{in}=C_0$ in all channels. (I) Measured steady-state concentration $C_{ss}/C_0$ (orange circles) and the product of the measured flux ratio $J/J_0$ and the model amplification $V_{ave}/v_{eff}$ (blue squares), versus channel width at $V_{max}=63.5~\mu$m/s. Panels H and I are at $V_{max}=63.5~\mu$m/s ($\dot\gamma=9.8~\mathrm{s^{-1}}$). Colors denote channel width in panels A--D and G--H (legend in A). Error bars in panels B and I are standard deviations; the corresponding standard errors of the mean are below $1\%$.}
			\label{fig:model}
		\end{figure*}

\textbf{Modeling exchange rates:}
The ratio of exchange rates determines the steady-state population balance, while their absolute values govern the accumulation dynamics. Since individual transitions cannot be resolved in our Eulerian recordings, we model the rates as
\begin{equation}
k_{DU}=\frac{a}{w},\qquad
k_{UD}=\dot\gamma b\left(1+\frac{\ell_c}{w}\right),
\label{eq:rates}
\end{equation}
where $a$ is an effective transfer velocity, $b$ is a dimensionless shear-to-escape factor, and $\ell_c$ is a characteristic confinement length.

The scaling $k_{DU}\propto1/w$ is supported by simulations of self-propelled ellipsoids undergoing Jeffery rotation, rotational diffusion, and run-and-tumble reorientation (Supporting Information, equations (S1) and (S2)). Our simulations show that the mean time to reach the edges grows approximately linearly with channel width and depends weakly on shear (Fig.~\ref{fig:tau_DU_Jeffery}). For $k_{UD}$, we assume shear-controlled escape with a confinement correction. The escape efficiency in general may depend on corner angle and bacterial swimming speed, which influence hydrodynamic attraction to surfaces \cite{Lauga2006, Berke2008, perez2024accumulation, Hill2007, Figueroa2015, junot2022run}.

The ratio of transition rates is
\begin{equation}
r=\frac{k_{DU}}{k_{UD}}
=\frac{A}{\dot\gamma(w+\ell_c)},
\qquad A=\frac{a}{b}.
\label{eq:r_model}
\end{equation}
Fitting Eq.~\eqref{eq:r_model} to the measured $C_U/C_D$ gives $A=1021.5~\mu$m/s and $\ell_c=105.3~\mu$m. The latter marks the crossover between shear-controlled escape and the confinement-dependent correction.

Steady-state measurements determine only $A=a/b$ and $\ell_c$. To determine the individual exchange rates, we solve Eqs.~\eqref{eq:Cd}--\eqref{eq:outlet_flux} over a range of $a$ with $b=a/A$ and the measured $V_{ave}$, $v_D$, $v_U$, $D_D$, and $D_U$.
For each channel, we initialize the model using the concentration measured at $t=0$ in Fig.~\ref{fig:three_regions}A, setting $C_D(x,0)=C_{in}$ and $C_U(x,0)=0$. The same measured concentration is used in the inlet boundary condition, Eq.~\eqref{eq:inlet_flux}.
Minimizing the sum of squared errors between simulated and measured concentration transients across all 24 combinations of channel width and flow at $x=3.58$~mm, yields $a=(1.24\,\pm\,0.03)\,\mu$m/s (Fig.~\ref{fig:parameter_a}) and $b=a/A=(1.21 \,\pm \,0.03)\times 10^{-3}$. The inferred downstream-to-upstream transition times, $\tau_{DU}=w/a$, range from 24 to 160~s. Measuring these times directly would require long-term Lagrangian tracking between successive encounters with the channel edges.

Figure~\ref{fig:model}A compares the measured normalized concentration with the simulated $C(x,t)=C_D(x,t)+C_U(x,t)$, averaged over the measurement region, for $V_{max}=63.5$ and $128.4~\mu$m/s. The remaining flows ($V_{max}=202.7$ and $265.5~\mu$m/s) are shown in Fig.~\ref{fig:last_flows_sim_and_exp}. 
The model reproduces the measured steady-state concentrations across all four flows and six channel widths using the same parameters $a$, $b$, and $\ell_c$ (Fig.~\ref{fig:model}B).

\textbf{Bacterial dispersion:}
Our model allows us to explore the downstream bacterial transport inside the channels.   
Figure~\ref{fig:model}C shows the simulated concentration profiles at $t=7$ and 14~min for all channel widths at $V_{max}=63.5~\mu$m/s. The fronts broaden diffusively, with $W_{front}^2\propto t$ (Fig.~\ref{fig:model}D), consistent with long-time Taylor--Aris dispersion. Here $W_{front}$ is defined as four standard deviations of the approximately Gaussian spatial derivative of the concentration profile (Supporting Information). The effective diffusivity is related below to the exchange rates between populations.

The steady-state concentration and the front velocity can also be obtained from a single effective population transported at $v_{eff}$, with $C_{ss}=V_{ave}C_{in}/v_{eff}$ (Eq.~(\ref{eq:concentration_ss_model})). However, a
one-species model has no separate $C_D$ and $C_U$, and therefore no exchange times $\tau_{DU}$ and $\tau_{UD}$, so it cannot address how these depend on confinement, flow or position. The exchange rates do not disappear from this description: they enter the effective diffusion coefficient $D_{eff}$ that controls how the front spreads. 
For a particle alternating between two states with different velocities ($v_D$ and $-v_U$) and diffusion coefficients ($D_D$ and $D_U$), $v_{eff}$ and $D_{eff}$ follow from the first two moments of its displacement~\cite{berezhkovskii2011effective}. Taking the downstream and upstream populations as the
        two states, which move with velocities $v_D$ and $-v_U$, this effective diffusion is 
        \begin{equation}
          \frac{D_{eff}}{V_{ave}\,w}
          = \frac{\mathrm{Pe}_D^{-1} + r\,\mathrm{Pe}_U^{-1}}{1+r}
          + \frac{r\,(\beta_D+\beta_U)^2}{(1+r)^2}\,\frac{1}{\mathrm{Da}} ,
          \label{eq:D_eff}
        \end{equation}
        where $\mathrm{Pe}_{D,U}=V_{ave}w/D_{D,U}$ (P\'{e}clet numbers) and
        $\mathrm{Da}=\kappa w/V_{ave}$ (Damk\"{o}hler number), with $\kappa=k_{DU}+k_{UD}$ the rate at which exchange between the D and U populations relaxes to steady state. The first term is the diffusion within each population,
        weighted by the fraction of time spent in it. The second is the dispersion
        produced by random switching between opposite directions. From the width of the front measured in the two-population model
        (Fig.~\ref{fig:model}D) we calculated $D_{eff}$, and confirmed that
        Eq.~(\ref{eq:D_eff}) applies here; the procedure is described in the
        Supporting Information.

The inferred transition times show distinct dependencies on confinement and flow (Fig.~\ref{fig:model}E--G). The downstream-to-upstream time $\tau_{DU}=w/a$ increases with channel width and depends weakly on flow, whereas the reverse time $\tau_{UD}=1/k_{UD}$ decreases with increasing shear. Their ratio, $r=\tau_{UD}/\tau_{DU}$, therefore favors upstream swimmers in narrower channels and at lower flow velocities. The predicted population ratios agree with the measured $C_U/C_D$ across all experimental conditions (Fig.~\ref{fig:k_ratios}).

Thus, the large concentration enhancement arises from the combined effects of differential bacterial supply and retention within the channels.

\textbf{Two different accumulation mechanisms:}
To obtain these results, we used the measured channel-specific inlet concentration $C_{in}$ in the boundary condition, Eq.~\eqref{eq:inlet_flux}. Assuming instead a common inlet concentration $C_{in}=C_0$ substantially underestimates the accumulation (Fig.~\ref{fig:model}H): in the narrowest channel, the model predicts $C_{ss}/C_0\approx3.6$, compared with the measured value of approximately 14. Thus, bacterial retention within the channels accounts for only part of the observed enhancement. In steady state, flux conservation gives $J=v_{eff}C_{ss}$. Normalizing by the reservoir concentration $C_0$ and introducing the passive-advection reference $J_0=V_{ave}C_0$, we obtain
\begin{equation}
\frac{C_{ss}}{C_0}=\frac{J}{J_0}\frac{V_{ave}}{v_{eff}}.
\label{eq:flux_enhancement}
\end{equation}

The first factor quantifies the enhanced bacterial flux relative to passive advection, while the second describes concentration amplification through retention within the channels (steady state in Fig.~\ref{fig:model}H). The near-conservation of the measured flux along each channel (Fig.~\ref{fig:three_regions}D) supports this steady-state description. Multiplying the measured $J/J_0$ by the model amplification $V_{ave}/v_{eff}$ closely reproduces the experimental concentration enhancement across channel widths (Fig.~\ref{fig:model}I). Thus, the large bacterial accumulation results from two contributions: an enhanced and different bacterial flux entering each channel and its subsequent amplification by bacterial retention within the channel.

\textbf{Axial variation in bacterial populations:}
The model captures the principal effects of confinement and flow but does not reproduce the small axial variation in steady-state concentration (plateaus of Fig.~\ref{fig:three_regions}A, shown for all positions in Fig.~\ref{fig:C_decreasing_with_x}A). Experimentally, the upstream-to-downstream population ratio $r=C_U/C_D$ decreases by approximately 10--15\% along the channel (Fig.~\ref{fig:C_decreasing_with_x}B), while the dimensionless velocities $\beta_D$ and $\beta_U$ remain nearly constant (Fig.~\ref{fig:C_decreasing_with_x}C). This decrease in $r$ accompanies the lower concentrations measured farther downstream. It suggests a sorting of bacteria by their upstream persistence: those that remain longer on the edges stay closer to the inlet, whereas those that leave the edges sooner are carried farther downstream. This sorting could potentially arise from heterogeneity in bacterial swimming speeds, run durations \cite{figueroa20203d}, or tumble-dependent escape from channel edges \cite{figueroa2020contamination}. Resolving these effects would require accounting for spatial variations in the exchange dynamics.

Finally, the localization of upstream swimmers near channel edges (the corners of the cross section), suggests that cross-sectional geometry may control bacterial retention beyond the effects of confinement and shear. Geometries with more or sharper corners could enhance accumulation, whereas wider corner angles may facilitate bacterial escape. This hypothesis remains to be tested.

\section{Conclusions}

We showed that swimming \textit{E. coli} can accumulate to concentrations several times higher than that of the supplying reservoir in straight microfluidic channels, with stronger enrichment under increased confinement and slower flow. This enhancement arises from two contributions: activity-dependent differences in bacterial fluxes entering channels supplied by the same reservoir, despite nearly identical mean fluid velocities, and bacterial retention through competing downstream transport and upstream swimming along channel edges. Accumulation develops through a concentration front that advances at the mean axial bacterial velocity, substantially below that of the carrier fluid. A two-population transport model captures the internal transport dynamics and allows us to infer exchange rates that cannot be resolved by conventional Eulerian tracking. We propose expressions for the exchange rates as functions of confinement and flow. These rates govern both the population balance and the longitudinal dispersion of the advancing front.

Our findings explain how physical transport processes can establish local bacterial abundances far above those of the surrounding suspension. This is important because local increases in bacterial concentration can trigger collective behaviors, including quorum sensing, biofilm formation, genetic exchange, and phenotypic differentiation \cite{mukherjee2019bacterial, mitra2024combatting, michaelis2023horizontal, madsen2012interconnection}. Understanding the physical processes that control bacterial accumulation may therefore help predict where these collective behaviors emerge in natural and engineered environments, from porous media to medical conduits; opening the possibility for transport process to orchestrate collective phenomena.

\section{Acknowledgments}
The authors thank Prof. Mykhailo Potomkin and Prof. Leo Radzihovsky for useful discussions. 

	This work was supported by NSF - 2340501 and the Boettcher Foundation's Webb-Waring Biomedical Research Program to N.F.M.; the NIH/CU Molecular Biophysics Program to A.G.G. and A.G.P., and the NIH Biophysics Training Grant T32 GM145437 to A.G.G.;
	N.F.M. also acknowledges support from the Institut Henri Poincar\'e (UAR 839 CNRS-Sorbonne Universit\'e) and LabEx CARMIN (ANR-10-LABX-59-01).

\section{METHODS}
	\label{sec:Methods}

	\subsection{Bacterial strain, culture, and suspension}
    	The wild-type \textit{E. coli} strain AB1157 expressing green fluorescent protein (GFP) was used. Cells were grown overnight in Luria Broth at 30$^\circ$C until reaching an optical density (OD) of $\sim$0.8 ($\lambda = 600 nm$), washed by centrifugation (2300$g$, 5~min), and resuspended in a motility medium containing 0.1~mM EDTA, 1~$\mu$M L-methionine, 10~mM sodium lactate, 6.2~mM K$_2$HPO$_4$, and 3.9~mM KH$_2$PO$_4$, in which bacteria remain motile but do not divide. The suspension was diluted 1:10 in the same medium and supplemented with 0.02\% PVP40 and 1-$\mu$m-diameter polystyrene microspheres ($\sim 2\times10^{8}$ particles/mL). This final suspension filled the inlet and outlet reservoirs. Bacteria were rendered nonmotile (Fig. \ref{fig:Setup}D) by treatment with $0.5\%$ (75 mM) sodium azide, a metabolic inhibitor that disrupts the proton-motive force required for flagellar rotation \cite{porter2019interplay, tipping2013quantification}
    
    \subsection{Microfluidic device}
    	The device was fabricated in PDMS by soft photolithography and bonded to glass plates pre-coated with a thin PDMS layer. It has six parallel channels with rectangular cross-section, widths of 30, 50, 70, 100, 150, and 200~$\mu$m, a common height of 12.4~$\mu$m, and a length of 14~mm from a shared circular inlet reservoir to a shared circular outlet reservoir (1~mm diameter each). Stainless steel tubes (0.6~mm diameter) attached to flexible tubing were inserted into the inlet and outlet.
    
    \subsection{Flow control and characterization}
    	Flow was driven by an ElveFlow OB1 pressure controller, which also filled the channels with the bacterial suspension. The fluid velocity at the center of each channel, $V_{max}$, was measured by tracking the polystyrene microspheres under brightfield illumination. $V_{ave}$ and $\dot\gamma$ were obtained from $V_{max}$ using the analytical solution for a rectangular duct. Because the channels share the same height, which is smaller than all widths, $V_{max}$ and $\dot\gamma$ differ by less than 5\% between channels under the same pressure drop, so each experiment is characterized by their averages over the six channels. Flow stability was checked every 15~min by switching to brightfield and imaging the microspheres.
    
    \subsection{Experimental protocol}
    	Before each measurement, a strong flow ($V_{max}\approx 2300~\mu$m/s) was applied for 5~min to remove accumulated bacteria and restore the inlet concentration throughout the channels. The flow was then reduced to the target value in under 1~s. Four target flows were used: $V_{max} = 63.5$, 128.4, 202.7, and 265.5~$\mu$m/s ($\dot\gamma = 9.8$, 19.9, 31.4, and 41.1~s$^{-1}$).
    
    	At each flow, the stage continuously cycled through four imaging positions: the inlet and 3.58, 6.07, and 10.74~mm downstream, recording 5~s at each position for $\sim$1~h. For the steady-state experiments (Fig. \ref{fig:3D_plot}), measurements were extracted from the 3.58~mm position, while the transient experiments (Fig.~\ref{fig:three_regions}) used measurements from all four positions.
    
    \subsection{Imaging}
    	Videos were recorded with an Olympus IX-83 inverted microscope with an ASI stage and a Hamamatsu ORCA-Flash4.0 V3 camera, using a 10$\times$ objective in fluorescence at 30~fps with 10~ms exposure. For multi-position experiments, the stage was programed to continuously move between positions while its position was recorded in real time.
    
    \subsection{Data analysis}
    	All data were processed with custom Python scripts, using Trackpy to detect bacteria and link them into trajectories. The bacterial concentration in each channel was the number of bacteria in the field of view divided by the corresponding channel volume, normalized by $C_0$. The steady-state concentration $C_{ss}$ is the time average over  from the final 20~min of measurements after $\tau_{ss}$. Bacteria were classified as upstream- or downstream-swimming from the sign of their axial velocity. Transverse profiles (Fig. \ref{fig:3D_plot}E) were accumulated over 5~min at steady state.

	\bibliography{concentration_bibliography}

@article{Altshuler2013,
  author  = {Altshuler, E and Mi{\~{n}}o, G and P{\'{e}}rez-Penichet, C and del R{\'{i}}o, L and Lindner, A and Rousselet, A and Cl{\'{e}}ment, E},
  journal = {Soft Matter},
  pages   = {1864--1870},
  title   = {{Flow-controlled densification and anomalous dispersion of E. coli through a constriction}},
  volume  = {9},
  year    = {2013}
}

@article{mukherjee2019bacterial,
  title={Bacterial quorum sensing in complex and dynamically changing environments},
  author={Mukherjee, Sampriti and Bassler, Bonnie L},
  journal={Nature Reviews Microbiology},
  volume={17},
  number={6},
  pages={371--382},
  year={2019},
  publisher={Nature Publishing Group UK London}
}

@article{mitra2024combatting,
  title={Combatting biofilm-mediated infections in clinical settings by targeting quorum sensing},
  author={Mitra, Arindam},
  journal={The Cell Surface},
  volume={12},
  pages={100133},
  year={2024},
  publisher={Elsevier}
}

@article{michaelis2023horizontal,
  title={Horizontal gene transfer of antibiotic resistance genes in biofilms},
  author={Michaelis, Claudia and Grohmann, Elisabeth},
  journal={Antibiotics},
  volume={12},
  number={2},
  pages={328},
  year={2023},
  publisher={MDPI}
}

@article{madsen2012interconnection,
  title={The interconnection between biofilm formation and horizontal gene transfer},
  author={Madsen, Jonas Stenl{\o}kke and Burm{\o}lle, Mette and Hansen, Lars Hestbjerg and S{\o}rensen, S{\o}ren Johannes},
  journal={FEMS Immunology \& Medical Microbiology},
  volume={65},
  number={2},
  pages={183--195},
  year={2012},
  publisher={Blackwell Publishing Ltd Oxford, UK}
}

@article{Berke2008,
  author    = {Berke, A P and Turner, L and Berg, H C and Lauga, E},
  journal   = {Physical Review Letters},
  number    = {3},
  pages     = {38102},
  publisher = {APS},
  title     = {{Hydrodynamic attraction of swimming microorganisms by surfaces}},
  volume    = {101},
  year      = {2008}
}

@article{Dentz_Creppy_Douarche_Clement_Auradou_2022,
 title={Dispersion of motile bacteria in a porous medium},
 author={Dentz, Marco and Creppy, Adama and Douarche, Carine and Cl{\'e}ment, Eric and Auradou, Harold},
 journal={Journal of Fluid Mechanics},
 volume={946},
 pages={A33},
 year={2022},
 publisher={Cambridge University Press}
}

@article{Ezhilan2015,
  author  = {Ezhilan, B and Saintillan, D},
  journal = {preprint},
  title   = {{Transport and rheology of a dilute active suspension in pressure-driven channel flow}},
  year    = {2014}
}

@article{Figueroa2013,
  author  = {Figueroa-Morales, N and Altshuler, E and Hern{\'{a}}ndez-Garc{\'{i}}a, A and Lage-Castellanos, A and Cl{\'{e}}ment, E},
  journal = {Rev. Cub. Fis.},
  number  = {1},
  pages   = {3--8},
  title   = {{Two-dimensional continuous model for bacterial flows through microfluidic channels}},
  volume  = {30},
  year    = {2013}
}

@article{Figueroa2015,
  author    = {Figueroa-Morales, Nuris and {Leonardo Mino}, Gaston and Rivera, Aramis and Caballero, Rogelio and Clement, Eric and Altshuler, Ernesto and Lindner, Anke},
  doi       = {10.1039/C5SM00939A},
  journal   = {Soft Matter},
  number    = {31},
  pages     = {6284--6293},
  publisher = {The Royal Society of Chemistry},
  title     = {{Living on the edge: transfer and traffic of E. coli in a confined flow}},
  url       = {http://dx.doi.org/10.1039/C5SM00939A},
  volume    = {11},
  year      = {2015}
}

@article{figueroa20203d,
  author    = {Figueroa-Morales, Nuris and Soto, Rodrigo and Junot, Gaspard and Darnige, Thierry and Douarche, Carine and Martinez, Vincent A and Lindner, Anke and Cl{\'{e}}ment, Eric},
  journal   = {Physical Review X},
  number    = {2},
  pages     = {21004},
  publisher = {APS},
  title     = {{3D spatial exploration by E. coli echoes motor temporal variability}},
  volume    = {10},
  year      = {2020}
}

@article{figueroa2020contamination,
  author  = {Figueroa-Morales, Nuris and Rivera, Aramis and Soto, Rodrigo and Lindner, Anke and Altshuler, Ernesto and Clement, Eric},
  journal = {Science Advances},
  title   = {{E. coli "super-contaminates" narrow ducts fostered by broad run-time distribution}},
  year    = {2020}
}

@article{Hill2007,
  author  = {Hill, J and Kalkanci, O and McMurry, J L and Koser, H},
  journal = {Physical Review Letters},
  number  = {088101},
  title   = {{Hydrodynamic Surface Interactions Enable Escherichia Coli to Seek Efficient Routes to Swim Upstream}},
  volume  = {98},
  year    = {2007}
}

@article{junot2019swimming,
  author    = {Junot, Gaspard and Figueroa-Morales, Nuris and Darnige, Thierry and Lindner, Anke and Soto, Rodrigo and Auradou, Harold and Cl{\'{e}}ment, Eric},
  journal   = {EPL (Europhysics Letters)},
  number    = {4},
  pages     = {44003},
  publisher = {IOP Publishing},
  title     = {{Swimming bacteria in Poiseuille flow: The quest for active Bretherton-Jeffery trajectories}},
  volume    = {126},
  year      = {2019}
}

@article{junot2022run,
  title     = {Run-to-tumble variability controls the surface residence times of E. coli bacteria},
  author    = {Junot, Gaspard and Darnige, Thierry and Lindner, Anke and Martinez, Vincent A and Arlt, Jochen and Dawson, Angela and Poon, Wilson CK and Auradou, Harold and Cl{\'e}ment, Eric},
  journal   = {Physical Review Letters},
  volume    = {128},
  number    = {24},
  pages     = {248101},
  year      = {2022},
  publisher = {APS}
}

@article{Kaya2012,
  author  = {Kaya, T and Koser, H},
  journal = {Biophysical Journal},
  pages   = {1514--1523},
  title   = {{Direct Upstream Motility in Escherichia coli}},
  volume  = {105},
  year    = {2012}
}

@article{Lauga2006,
  author  = {Lauga, E and DiLuzio, W R and Whitesides, G M and Stone, H A},
  journal = {Biophysical Journal},
  pages   = {400--412},
  title   = {{Swimming in Circles: Motion of Bacteria near Solid Boundaries}},
  volume  = {90},
  year    = {2006}
}

@article{Marcos2012,
  author  = {Marcos and Fu, H C and Powers, T R and Stocker, R},
  journal = {PNAS},
  number  = {13},
  pages   = {4780--4785},
  title   = {{Bacterial rheotaxis}},
  volume  = {109},
  year    = {2012}
}

@article{mathijssen2019oscillatory,
  author    = {Mathijssen, Arnold J T M and Figueroa-Morales, Nuris and Junot, Gaspard and Cl{\'{e}}ment, {\'{E}}ric and Lindner, Anke and Z{\"{o}}ttl, Andreas},
  journal   = {Nature communications},
  number    = {1},
  pages     = {3434},
  publisher = {Nature Publishing Group},
  title     = {{Oscillatory surface rheotaxis of swimming E. coli bacteria}},
  volume    = {10},
  year      = {2019}
}

@article{Rusconi2014,
  author    = {Rusconi, R and Guasto, J S and Stocker, R},
  journal   = {Nature Physics},
  publisher = {Nature Publishing Group},
  title     = {{Bacterial transport suppressed by fluid shear}},
  year      = {2014}
}

@article{saragosti2012modeling,
  author    = {Saragosti, J and Silberzan, P and Buguin, A},
  journal   = {PloS one},
  number    = {4},
  pages     = {e35412},
  publisher = {Public Library of Science},
  title     = {{Modeling E. coli tumbles by rotational diffusion. Implications for chemotaxis}},
  volume    = {7},
  year      = {2012}
}

@article{costanzo2012transport,
  title={Transport of self-propelling bacteria in micro-channel flow},
  author={Costanzo, A and Di Leonardo, Roberto and Ruocco, Giancarlo and Angelani, Luca},
  journal={Journal of Physics: Condensed Matter},
  volume={24},
  number={6},
  pages={065101},
  year={2012},
  publisher={IoP Publishing}
}

@article{ZottlStark2012,
  title     = {Nonlinear Dynamics of a Microswimmer in Poiseuille Flow},
  author    = {Z\"ottl, Andreas and Stark, Holger},
  journal   = {Phys. Rev. Lett.},
  volume    = {108},
  issue     = {21},
  pages     = {218104},
  numpages  = {4},
  year      = {2012},
  month     = {May},
  publisher = {American Physical Society},
  doi       = {10.1103/PhysRevLett.108.218104},
  url       = {https://link.aps.org/doi/10.1103/PhysRevLett.108.218104}
}

@article{perez2024accumulation,
  title={Accumulation and depletion of E. coli in surfaces mediated by curvature},
  author={P{\'e}rez-Estay, Benjam{\'\i}n and Cordero, Mar{\'\i}a Luisa and Sep{\'u}lveda, N{\'e}stor and Soto, Rodrigo},
  journal={Physical Review E},
  volume={109},
  number={5},
  pages={054601},
  year={2024},
  publisher={APS}
}

@article{zottl2013periodic,
  title={Periodic and quasiperiodic motion of an elongated microswimmer in Poiseuille flow},
  author={Z{\"o}ttl, Andreas and Stark, Holger},
  journal={The European Physical Journal E},
  volume={36},
  number={1},
  pages={4},
  year={2013},
  publisher={Springer}
}

@article{brown2025boundary,
  title={Boundary accumulation of active rods in microchannels with elliptical cross-section},
  author={Brown, Chase and Potomkin, Mykhailo and Ryan, Shawn D},
  journal={Physical Review E},
  volume={112},
  number={4},
  pages={045407},
  year={2025},
  publisher={APS}
}

@article{palos2026contamination,
  title={Contamination dynamics of active rods in long microchannels},
  author={Palos, Jason and Brown, Chase and Potomkin, Mykhailo and Ryan, Shawn D},
  journal={arXiv preprint arXiv:2610.09204},
  year={2026}
}

@article{potomkin2017focusing,
  title={Focusing of active particles in a converging flow},
  author={Potomkin, Mykhailo and Kaiser, Andreas and Berlyand, Leonid and Aranson, Igor},
  journal={New Journal of Physics},
  volume={19},
  number={11},
  pages={115005},
  year={2017},
  publisher={IOP Publishing}
}

@article{porter2019interplay,
  title={Interplay of motility and polymer-driven depletion forces in the initial stages of bacterial aggregation},
  author={Porter, Michael K and Preska Steinberg, Asher and Ismagilov, Rustem F},
  journal={Soft Matter},
  volume={15},
  number={35},
  pages={7071--7079},
  year={2019},
  publisher={The Royal Society of Chemistry}
}

@article{maretvadakethope2023interplay,
  title={The interplay between bulk flow and boundary conditions on the distribution of microswimmers in channel flow},
  author={Maretvadakethope, Smitha and Hazel, Andrew L and Vasiev, Bakhti and Bearon, Rachel N},
  journal={Journal of Fluid Mechanics},
  volume={976},
  pages={A13},
  year={2023},
  publisher={Cambridge University Press}
}

@article{tipping2013quantification,
  title={Quantification of flagellar motor stator dynamics through in vivo proton-motive force control},
  author={Tipping, Murray J and Steel, Bradley C and Delalez, Nicolas J and Berry, Richard M and Armitage, Judith P},
  journal={Molecular microbiology},
  volume={87},
  number={2},
  pages={338--347},
  year={2013},
  publisher={Wiley Online Library}
}

@article{peng2020upstream,
  title={Upstream swimming and Taylor dispersion of active Brownian particles},
  author={Peng, Zhiwei and Brady, John F},
  journal={Physical Review Fluids},
  volume={5},
  number={7},
  pages={073102},
  year={2020},
  publisher={APS}
}

@article{berezhkovskii2011effective,
  title={Effective drift and diffusion of a particle jumping between mobile and immobile states},
  author={Berezhkovskii, Alexander M and Bezrukov, Sergey M},
  journal={Journal of electroanalytical chemistry},
  volume={660},
  number={2},
  pages={352--355},
  year={2011},
  publisher={Elsevier}
}

@book{crank1979mathematics,
  title={The mathematics of diffusion},
  author={Crank, John},
  year={1979},
  publisher={Oxford university press}
}

@article{tao2026invasion,
  title={Invasion of bacteria swimming upstream into microstructured devices},
  author={Tao, Ran and Th{\'e}ry, Albane and Que, Suya and Mathijssen, Arnold JTM},
  journal={Newton},
  volume={2},
  number={1},
  year={2026},
  publisher={Elsevier}
}

@article{carslaw1962conduction,
  title={Conduction of heat in solids},
  author={Carslaw, Horatio Scott and Jaeger, John Conrad and Feshbach, Herman},
  journal={Physics Today},
  volume={15},
  number={11},
  pages={74--76},
  year={1962},
  publisher={American Institute of Physics}
}

@article{tailleur2008statistical,
  title={Statistical mechanics of interacting run-and-tumble bacteria},
  author={Tailleur, Julien and Cates, Michael E},
  journal={Physical review letters},
  volume={100},
  number={21},
  pages={218103},
  year={2008},
  publisher={APS}
}

@article{ahmed2008experimental,
  title={Experimental verification of the behavioral foundation of bacterial transport parameters using microfluidics},
  author={Ahmed, Tanvir and Stocker, Roman},
  journal={Biophysical journal},
  volume={95},
  number={9},
  pages={4481--4493},
  year={2008},
  publisher={Elsevier}
}

@article{ganesh2023numerical,
  title={Numerical modeling of dispersion of swimming bacteria in a Poiseuille flow},
  author={Ganesh, A and Douarche, C and Dentz, Marco and Auradou, Harold},
  journal={Physical Review Fluids},
  volume={8},
  number={3},
  pages={034501},
  year={2023},
  publisher={APS}
}

@article{maleki2024activity,
  title={Activity-induced asymmetric dispersion in confined channels with constriction},
  author={Maleki, Armin and Ghodrat, Malihe and Pagonabarraga, Ignacio},
  journal={Physical Review Fluids},
  volume={9},
  number={1},
  pages={013103},
  year={2024},
  publisher={APS}
}

@article{dehkharghani2019bacterial,
  title={Bacterial scattering in microfluidic crystal flows reveals giant active Taylor--Aris dispersion},
  author={Dehkharghani, Amin and Waisbord, Nicolas and Dunkel, J{\"o}rn and Guasto, Jeffrey S},
  journal={Proceedings of the National Academy of Sciences},
  volume={116},
  number={23},
  pages={11119--11124},
  year={2019},
  publisher={National Academy of Sciences}
}

% Supplementary Material
\clearpage
\onecolumngrid

% Reset figure numbering to S1, S2, ...
\setcounter{figure}{0}
\renewcommand{\thefigure}{S\arabic{figure}}

% Supplementary equations: (S1), (S2), ...
\setcounter{equation}{0}
\renewcommand{\theequation}{S\arabic{equation}}

\section*{Supporting Information}

\section{Characteristic accumulation time landscape}

\begin{figure}[htbp]
\centering
\includegraphics[width=0.6\textwidth]{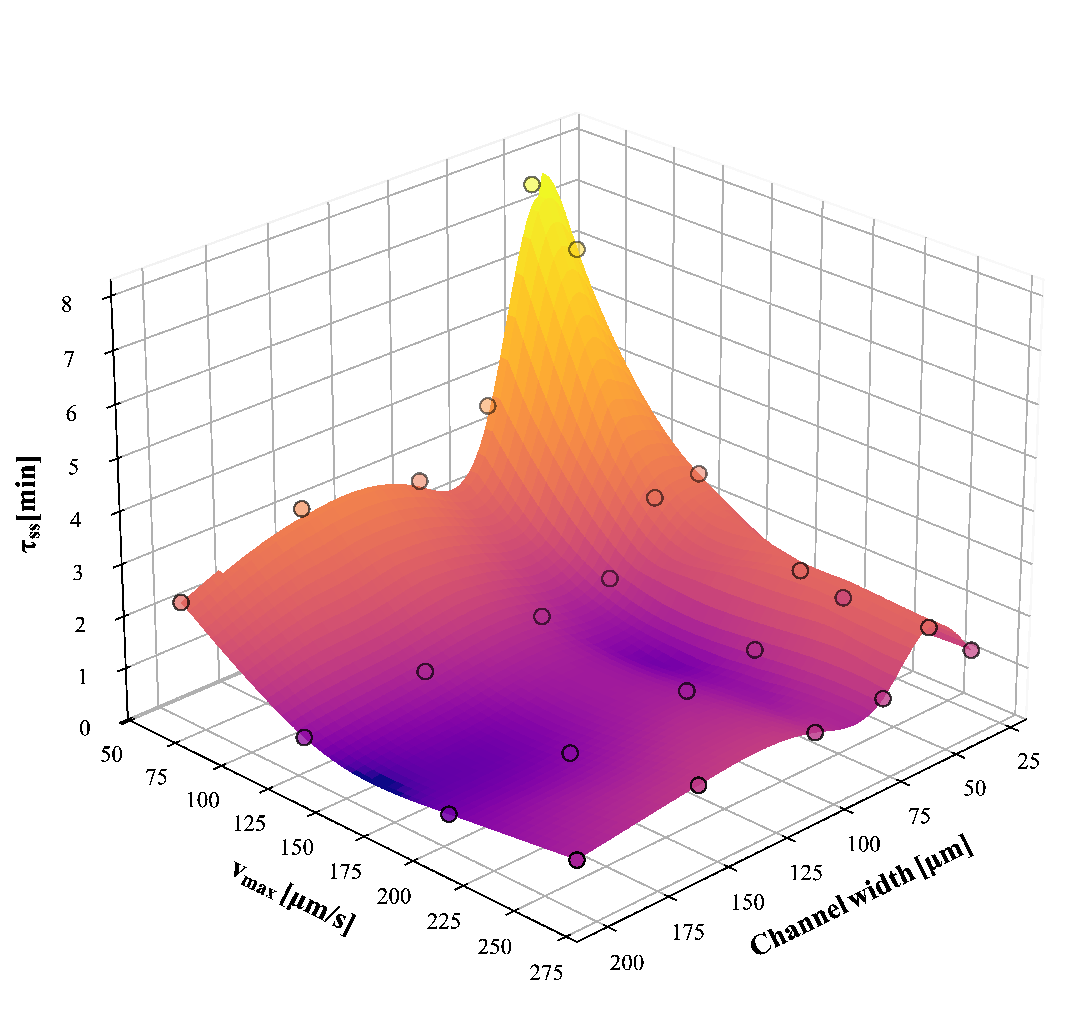}
\caption{Characteristic accumulation time, $\tau_{ss}$, at $x = 3.58$~mm as a function of channel width and maximum flow velocity, $V_{max}$. Points represent measurements; the surface shows smooth interpolation.}
\label{fig:tau_ss_3D_plot}
\end{figure}

\section{Three-dimensional simulations of bulk swimming bacteria}

To estimate how the time for bacteria to reach the channel edges depends on confinement and shear, we first solved the Stokes equations in each rectangular channel to obtain realistic three-dimensional fluid velocity profiles. We then simulated bacterial swimming in these flow fields, including shear-induced reorientation, rotational diffusivity, and run-and-tumble dynamics but excluding wall and corner interactions to isolate bulk effects.

Bacteria were modeled as prolate spheroids of aspect ratio $s=8$ (semi-axes $a=4\,\mu$m and $b=0.5\,\mu$m), with position $\mathbf{x}$ and unit orientation vector $\boldsymbol{\tau}$ evolving according to
\begin{align}
\frac{\mathrm{d}\mathbf{x}}{\mathrm{d}t} &= \mathbf{u} + v_s\,\boldsymbol{\tau}, \\
\frac{\mathrm{d}\boldsymbol{\tau}}{\mathrm{d}t} &=
(\mathbf{I}-\boldsymbol{\tau}\boldsymbol{\tau}^{\mathrm{T}})\cdot
(\gamma\mathbf{E}+\boldsymbol{\Omega})\cdot\boldsymbol{\tau}
+\sqrt{2D_r}\,\boldsymbol{\xi}(t),
\end{align}
where $\mathbf{u}$ is the computed fluid velocity, $\mathbf{E}=\tfrac12(\nabla\mathbf{u}+\nabla\mathbf{u}^{\mathrm{T}})$ and $\boldsymbol{\Omega}=\tfrac12(\nabla\mathbf{u}-\nabla\mathbf{u}^{\mathrm{T}})$ are the strain-rate and vorticity tensors, respectively, $\gamma=(s^2-1)/(s^2+1)$ is the Bretherton constant, and $\boldsymbol{\xi}(t)$ is unit Gaussian white noise. Translational diffusion was neglected. Bacteria swim at $v_s=20\,\mu$m/s and undergo stochastic run-and-tumble dynamics, with run durations drawn from a log-normal distribution following \cite{figueroa20203d}. During runs, rotational diffusion is given by $D_r=k_BT/(6\eta V_p g_\perp)$, where $V_p=4\pi ab^2/3$ is the spheroid volume and $g_\perp$ its shape factor, evaluated at $T=300$~K and $\eta=1$~mPa\,s.
During tumbles, which last $0.1$~s, the swimming speed decreases to $2\,\mu$m/s and the rotational diffusivity increases to $D_r^{\rm tumble}=3.5$~rad$^2$/s \cite{saragosti2012modeling}.

Using the experimental channel geometries and the lowest flow rate, $V_{max}=(63.5\pm0.8)~\mu$m/s, we simulated bacteria entering the channels at a uniform inlet concentration $C_0$, with an incoming flux $V_{ave}C_0$. 

\begin{figure}[htbp]
    \centering
    \includegraphics[width=0.5\textwidth]{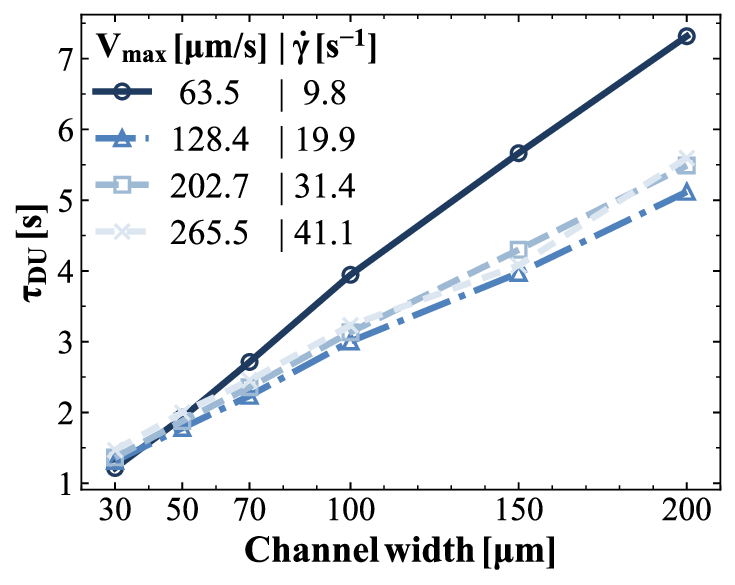}
\caption{Mean transition time, $\tau_{DU}$, as a function of channel width for each flow velocity, estimated from simulated trajectories as the time to travel from a $1\times1~\mu$m$^2$ region near a channel edge to an equivalent region a distance $\ell$ downstream.}
\label{fig:tau_DU_Jeffery}
\end{figure}

\begin{figure}[htbp]
\centering
\includegraphics[width=0.5\textwidth]{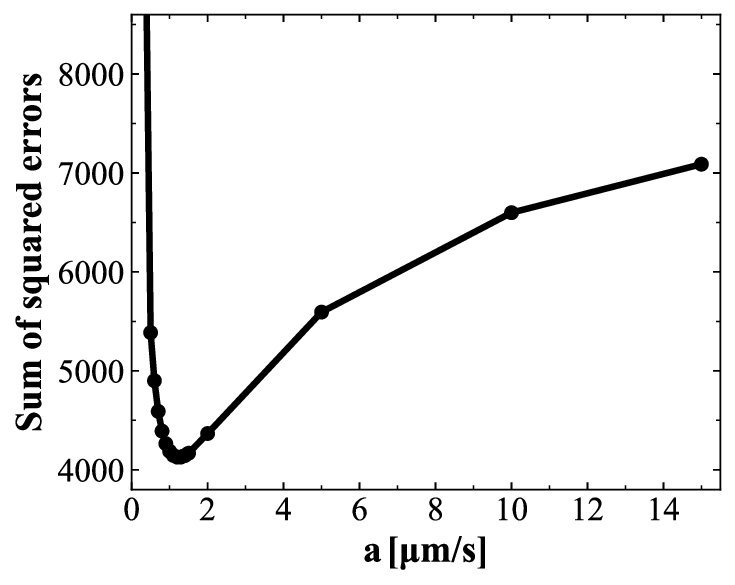}
\caption{Estimation of parameter $a$. Sum of squared errors between simulated and measured $C/C_0$ versus time, summed over all channels, as a function of $a$. The minimum is at $a=(1.24\,\pm\,0.03)\,\mu$m/s}
\label{fig:parameter_a}
\end{figure}

\begin{figure}[htbp]
\centering
\includegraphics[width=1\textwidth]{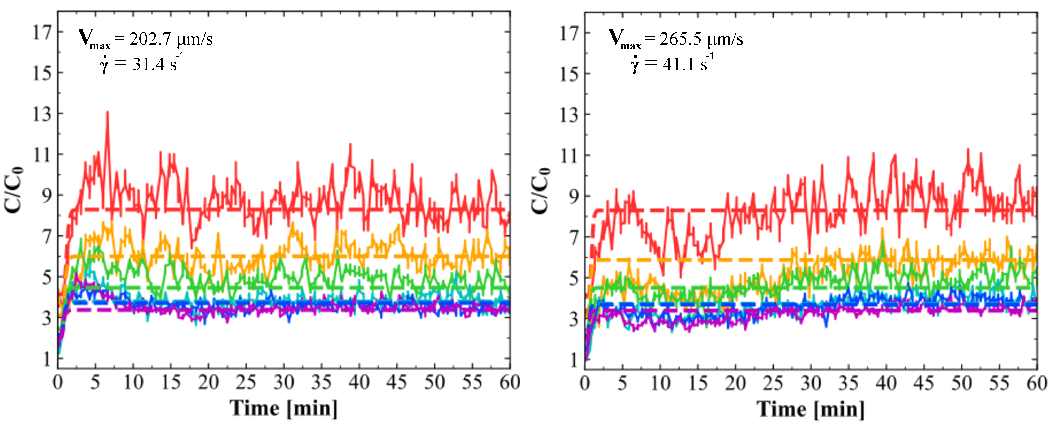}
\caption{Measured (noisy) and simulated (dashed) $C/C_0$ versus time in channels of 30--200~$\mu$m width at $V_{max}=202.7~\mu$m/s (left) and $265.5~\mu$m/s (right). The other two flows are shown in Figs.~4A.}
\label{fig:last_flows_sim_and_exp}
\end{figure}

\begin{figure}[htbp]
\centering
\includegraphics[width=1\textwidth]{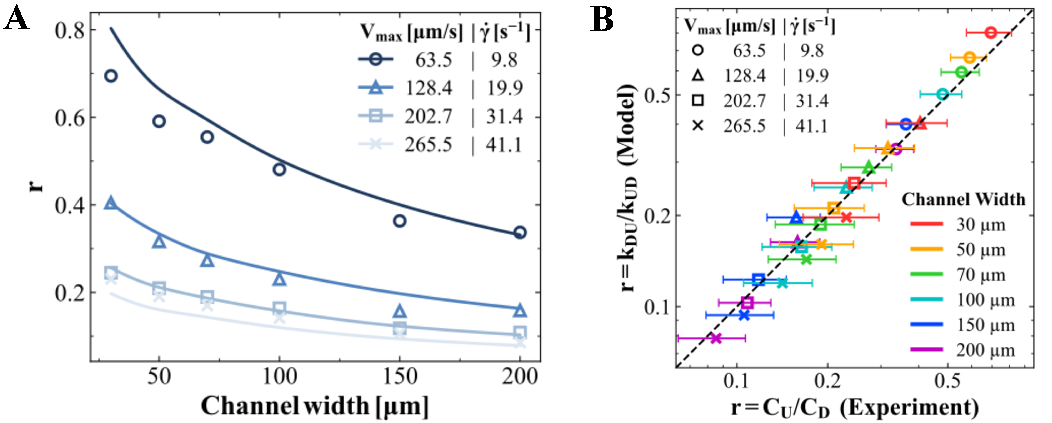}
\caption{(A)~Ratio $r$ as a function of the channel width for each maximum flow velocity $V_{\mathrm{max}}$. Symbols show the measured ratio $r=C_U/C_D$, and solid lines show the model prediction $r=k_{DU}/k_{UD}$. Increasing the flow shortens the time bacteria spend on the edges and lowers $r$.
(B)~Model ratio $r=k_{DU}/k_{UD}$ versus the measured $C_U/C_D$ for all widths and flows. The dashed line indicates identity (perfect agreement). The same values of parameters $a$, $b$, and $l_c$ fit all 24 combinations of flow and width. Error bars are standard deviations; the corresponding standard errors of the mean are below 1\%.}
\label{fig:k_ratios}
\end{figure}

\begin{figure}[htbp]
\centering
\includegraphics[width=1\textwidth]{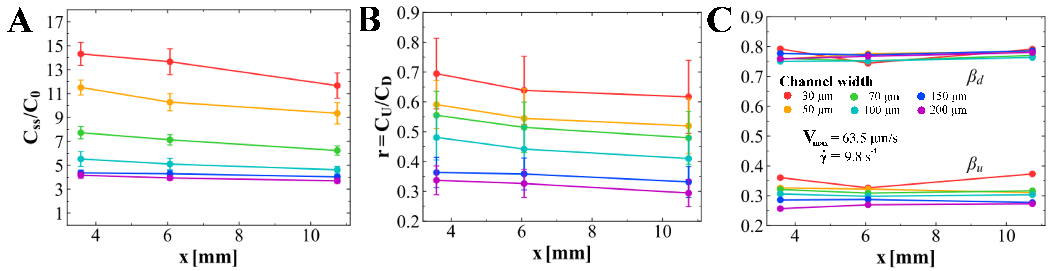}
\caption{(A)~Steady-state concentration $C_{ss}/C_0$ versus axial position $x$ for each channel width. (B)~Measured population ratio $r=C_U/C_D$ and (C)~dimensionless velocities $\beta_D$ and $\beta_U$ versus $x$. The ratio $r$ decreases with $x$ while the $\beta$'s do not. All panels are at $V_{max}=63.5~\mu$m/s ($\dot\gamma=9.8~\mathrm{s^{-1}}$). Colors denote channel width in all panels (legend in C). Error bars in panels A and B are standard deviations; the corresponding standard errors of the mean are below $1\%$.}
\label{fig:C_decreasing_with_x}
\end{figure}

We estimated the downstream-to-upstream transition time, $\tau_{DU}$, from simulated trajectories. We defined it as the time required for a bacterium to travel from a $1\times1~\mu$m$^2$ region near a channel edge to an equivalent region a distance $\ell$ downstream. The mean times, calculated for each channel width and flow velocity, are shown in Fig.~\ref{fig:tau_DU_Jeffery}.

\section{Parameter estimation from concentration transients}

\clearpage

\section{Additional Measurements of Concentration versus time}

\section{Measured and modeled population ratio}

\clearpage

\section{Axial variation of concentration and exchange parameters}

\section{Front width and effective diffusion coefficient}
For $t\gg1/\kappa$, with $\kappa=k_{DU}+k_{UD}$, the two populations are locally
in exchange equilibrium and the total concentration $C=C_D+C_U$ spreads as a
single population with drift $v_{eff}$ and diffusion
coefficient $D_{eff}$~\cite{berezhkovskii2011effective}. Away from the inlet and outlet,
a front between a uniform initial concentration $C_i$ and the plateau $C_{ss}$
therefore has the standard profile of a step spreading in an
advection--diffusion equation~\cite{crank1979mathematics, carslaw1962conduction},
\begin{equation}
  C(x,t) = C_i + \Delta C\,\tfrac12\,
  \mathrm{erfc}\!\left(\frac{x-v_{eff}t}{2\sqrt{D_{eff}t}}\right),
  \qquad \Delta C = C_{ss}-C_i .
  \label{eq:front_profile}
\end{equation}
The front center moves at $v_{eff}$, and its slope is a Gaussian of variance
$\sigma^2=2D_{eff}t$ whose maximum, at the center, is
$\Delta C/(\sqrt{2\pi}\,\sigma)=\Delta C/\sqrt{4\pi D_{eff}t}$. Comparing the
measured maximum slope with this Gaussian gives
\begin{equation}
  \sigma = \frac{C_{ss}-C_i}{\sqrt{2\pi}\,\max_x|\partial_x C|}.
\end{equation}
We define the front width as four standard deviations, so that it spans
$\pm2\sigma$ of the slope distribution (about 95\% of its area),
\begin{equation}
  W_{front}(t) = 4\sigma
  = \frac{4\,(C_{ss}-C_i)}{\sqrt{2\pi}\,\max_x|\partial_x C|}
  \quad\Rightarrow\quad W_{front}^2 = 16\sigma^2 = 32\,D_{eff}\,t .
  \label{eq:W2}
\end{equation}
This definition is easy to evaluate on the model solutions and does not require
choosing a concentration threshold.

\begin{figure}[htbp]
\centering
\includegraphics[width=0.5\textwidth]{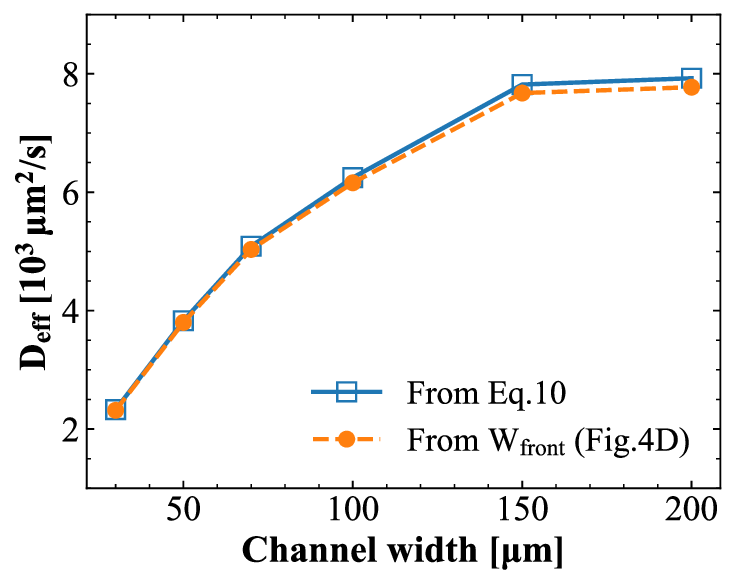}
\caption{
Effective diffusion coefficient $D_{\mathrm{eff}}$ versus channel width. Open squares show the prediction from Eq.~\eqref{eq:D_eff}, while solid circles show values extracted from the model front spreading using $D_{\mathrm{eff}}=(1/32)\,dW_{\mathrm{front}}^2/dt$ (Eq.~\eqref{eq:W2}). The fits are restricted to $t\gg1/\kappa$, when the two populations have reached local exchange equilibrium and the front is sufficiently far from the inlet and outlet. The two estimates agree within 2\% across all channel widths.
}
\label{fig:D_eff}
\end{figure}

To test Eq.~(\ref{eq:D_eff}), we computed $W_{front}(t)$ from the model solutions (Fig.~4C) and obtained $D_{eff}$ from a linear fit (Fig.~4D and Eq.\ref{eq:W2}) over the times when the front is away from the inlet and outlet and $t\gg1/\kappa$. The resulting $D_{eff}$ agrees with Eq.~(\ref{eq:D_eff}) to within 2\% for all channel widths (Fig.~\ref{fig:D_eff}).

%%% Add this line AFTER all your figures and tables
%\FloatBarrier

\end{document}